\documentclass[aps,prl,reprint,superscriptaddress,amsmath,amssymb,longbibliography]{revtex4-2}

\usepackage{graphics}
\usepackage{bm}
\usepackage{bbm}
\usepackage{amsmath}
\usepackage{amssymb}
\usepackage{graphicx}
\usepackage{amsthm}
\usepackage{comment}
\usepackage{mathtools}
\usepackage{bbold}
\usepackage[titletoc]{appendix}
\usepackage[dvipsnames]{xcolor}
\usepackage{courier}
\usepackage{hyperref}
\usepackage{xcolor}
\usepackage{xpatch}
\usepackage{accents}

\newcommand{\prlhead}[1]{\textit{#1}---\ignorespaces}

\definecolor{airforceblue}{rgb}{0.36, 0.54, 0.66}
\definecolor{darkolivegreen}{rgb}{0.33, 0.42, 0.18}
\definecolor{cerulean}{rgb}{0.0, 0.48, 0.65}

\hypersetup{
    colorlinks=true,
    linkcolor=cerulean,
    filecolor=magenta,
    citecolor=darkolivegreen,
    urlcolor=airforceblue,
}

\usepackage{float}

\newcommand{\ket}[1]{|#1\rangle}
\newcommand{\bra}[1]{\langle #1|}
\newcommand{\braket}[2]{\langle #1 \hspace{1pt} | \hspace{1pt} #2 \rangle}
\newcommand{\ketbra}[2]{| \hspace{1pt} #1 \rangle \langle #2 \hspace{1pt} |}

\newtheorem{theorem}{Theorem}
\newtheorem{definition}{Definition}

\newtheorem{corollary}{Corollary}
\newtheorem{lemma}{Lemma}
\newtheorem{prop}{Proposition}

\newtheorem{obs}{Observation}

\newcommand{\nc}[1]{\textcolor{teal}{#1}}

\begin{document}

\title{Nested resource theories of entanglement and fermionic non-gaussianity}

\author{N. Gigena}
\affiliation{IFLP/CONICET and Departamento  de F\'{\i}sica,
   Universidad Nacional de La Plata, C.C. 67, La Plata (1900), Argentina}

\author{N. L. Diaz}
\affiliation{Information Sciences, Los Alamos National Laboratory, Los Alamos, New Mexico 87545, USA}
\affiliation{Center for Non-Linear Studies, Los Alamos National Laboratory, Los Alamos, NM 87545, USA}

\author{Federico Petrovich}
\affiliation{Information Sciences, Los Alamos National Laboratory, Los Alamos, New Mexico 87545, USA}

\author{R. Rossignoli}
\affiliation{Instituto de F\'isica La Plata, CONICET, and Depto.\ de F\'isica, Facultad de Ciencias Exactas, Universidad Nacional de La Plata, C.C. 67, La Plata (1900), Argentina}
\affiliation{Comisi\'on de Investigaciones Cient\'ificas (CIC), La Plata (1900), Argentina}

\author{M. Cerezo}
\thanks{cerezo@lanl.gov}
\affiliation{Information Sciences, Los Alamos National Laboratory, Los Alamos, New Mexico 87545, USA}

\begin{abstract}
The resource theory of entanglement (${\rm ET}$) and those for fermionic non-Gaussianity, both at fixed particle number (${\rm FPNG}$) and without this restriction (${\rm NG}$), are generally treated as distinct. Here we show that every invertible local operation in ${\rm ET}$ can be realized as a branch of an ${\rm FPNG}$ instrument, implying that each entanglement interconvertibility class is contained within an ${\rm FPNG}$ class. For qubit systems only, this correspondence extends to all free operations, instruments, and states, establishing the hierarchy ${\rm ET}\subset{\rm FPNG}\subset{\rm NG}$ meaning that all free operations, instruments and states in the resource theory of entanglement can be recovered from that of non-Gaussianity by enforcing fixed-particle, as well as locality and distinguishability.
\end{abstract}
\maketitle

\prlhead{Introduction} Quantum resource theories (QRTs) characterize quantum states and their transformations relative to a prescribed set of free operations \cite{chitambar2019quantum, brandao2015reversible, diaz2025unified}. In ET, these are local operations and classical communication (LOCC) \cite{PV.07, horodecki2009quantum, chitambar2014everything}, which can prepare precisely the convex hull of pure product states. Indeed, the defining feature of ET is its reliance on a partition into distinguishable, locally addressable subsystems, which determines both its free operations and its free states.

This operational framework does not directly extend to indistinguishable fermions, since individual particles cannot be independently addressed. Several alternative approaches have therefore been proposed, falling into two categories: \emph{mode entanglement} \cite{zanardi2002quantum,shi2003quantum,friis2013fermionic} and \emph{particle entanglement} \cite{schliemann2001quantum,schliemann2001double,eckert2002quantumcorrelations,ghirardi2002entanglement,pavskauskas2001quantum,wiseman2003entanglement,iemini2013computable,oszmaniec2013universal,sarosi2014entanglement,gigena2017bipartite,majtey2016multipartite,leone2026fermionic,petrovich2026symmetryresolved} (also dubbed fermionic entanglement, fermionic magic, or genuine fermionic correlations). Mode entanglement preserves the LOCC framing by means of partitioning the single-particle Hilbert space, thus renouncing the possibility of taking individual fermions as systems. Conversely, particle entanglement aims at keeping the one-body framing at the price of relinquishing locality. This leads to the QRTs of non-Gaussianity (NG) for general fermionic states and fixed-particle-number non-Gaussianity (FPNG), also known as one-body entanglement~\cite{gigena2020one}, when restricting to a fixed particle-number sector. In ${\rm NG}$, fermionic linear optics (FLO) and Gaussian operations~\cite{bravyi2004lagrangian} are free, as these preserve the convex hull of Gaussian states. In ${\rm FPNG}$, the free operations correspond to passive FLO (PFLO), while the pure free states are Slater determinants (SDs).

While it is easy to see that the mode entanglement reduces to standard entanglement for single-occupancy states \cite{chen2015universal}, an analogous reduction is not known for the QRTs in the alternative particle entanglement framing. Importantly, embedding distinguishable systems into the single-occupancy sector, or representing their operators through second quantization or the Jordan--Wigner transformation, certainly does not establish an inclusion of QRTs. Indeed, even when individual LOCC operations admit fermionic representations, these need not form complete free instruments on the full fermionic Hilbert space. Establishing such an inclusion requires proving that every LOCC instrument can be implemented by a PFLO one, with the correct outcome-conditioned action on the single-occupancy sector.

\begin{figure}[t!]
    \centering
    \includegraphics[width=1\linewidth]{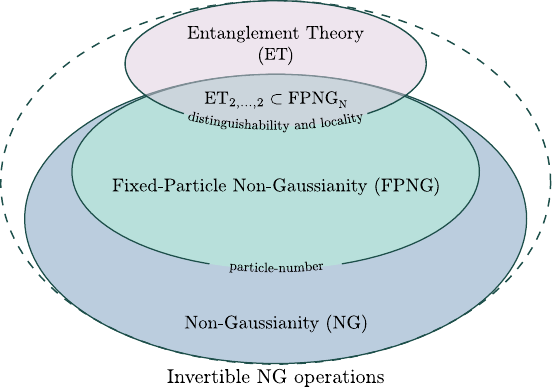}
    \caption{Operational hierarchy of entanglement theory (ET), fixed-particle-number non-Gaussianity (FPNG), and general fermionic non-Gaussianity (NG). For local qubits, ET is recovered by restricting FPNG to the single-occupancy sector and enforcing locality and distinguishability. Lifting the fixed-particle-number restriction extends FPNG to NG. For arbitrary local dimensions, the inclusion of complete LOCC instruments need not hold, but invertible SLOCC transformations remain realizable as branches of free fermionic instruments, yielding nested interconvertibility classes.}
    \label{fig: hierarchy}
\end{figure}

In this work we prove that this is indeed possible for qubit systems. Specifically, FPNG contains ${\rm ET}$ as a sub-theory in the single-occupancy sector defined by a specified partition when locality and distinguishability are enforced as operational restrictions. Remarkably, this inclusion holds if and only if every local dimension is two. In higher local dimensions, the state-space embedding remains available, but there exist local instruments that cannot be implemented by PFLO operations. Furthermore, the hierarchy extends to NG when the fixed-particle-number restriction is lifted. We can formalize this hierarchy by denoting as ${\rm ET}_{d_1,\ldots,d_N}$ the entanglement QRT for a system of $N$ parties with local dimensions $d_1,\ldots,d_N$, and as ${\rm FPNG}_{M}$ the QRT for $M$-fermion states. Thus, as shown in Fig.~\ref{fig: hierarchy},
\begin{equation}
\label{eq: QRThierarchy}
{\rm ET}_{2,\ldots,2}\subset{\rm FPNG}_{N}\subset{\rm NG},
\end{equation}
so that the three theories describe quantum correlations between fermions under nested operational constraints.

Beyond this QRT inclusion, we show that an inclusion persists at the level of individual invertible operations irrespective of the local dimension in ${\rm ET}$. Namely, any invertible stochastic LOCC (SLOCC) operation can be implemented as a branch of a PFLO instrument. As a consequence, each entanglement SLOCC class is contained within a fermionic non-Gaussianity class, although distinct entanglement classes may merge under the enlarged set of free operations~\cite{levay2008three,SL.14}. In what follows, we construct this hierarchy by first expressing ${\rm ET}$ in the formalism of second quantization.

\prlhead{Entanglement in second quantization} To establish a connection between the ET and fermionic QRTs, we first identify how distinguishable subsystems can be represented within a system of identical fermions. Let $\mathcal H_{\rm sp}$ be the $n$-dimensional single-particle (sp) Hilbert space of an $N$-fermion system, and ${\cal F}_N = \wedge^N\mathcal H_{\rm sp}$ the ensuing $N$-particle space, where $\wedge^N$ denotes the $N$-th exterior power. The set of single-occupancy states is then defined as follows:

\begin{definition}
Let $\{{\cal H}_1,\ldots,{\cal H}_N\}$ be a partition of the sp
space into orthogonal subspaces, such that
${\cal H}_{\rm sp} = \bigoplus_{p=1}^N \mathcal{H}_p$.
The single-occupancy sector ${\cal F}_N^{so}$ of ${\cal F}_N$ is
\begin{equation}
{\cal F}_N^{so} =
\left\{
\ket{\Psi_N}\in {\cal F}_N:
\hat N_p\ket{\Psi_N}\!=\!\ket{\Psi_N}\,,
\ \forall\,p
\right\},
\end{equation}
with $\hat N_p$ the particle-number operator in $\mathcal H_p$.
\end{definition}

\begin{figure}[t]
\centering
\includegraphics[width=1\linewidth]{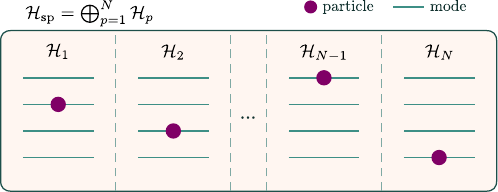}
\caption{Representation of occupancies in an $N$-particle single-occupancy state.
The single-particle space $\mathcal H_{\rm sp}$ is partitioned into $N$ orthogonal bins, each of which is occupied by exactly one fermion.}
\label{fig: single occupancy}
\end{figure}

A single-occupancy state is one in which every site $\mathcal H_p$ is occupied by exactly one particle (Fig.~\ref{fig: single occupancy}). Now, let $\{c^\dagger_{pi}\}_{i=1}^{d_p}$ be canonical fermion operators creating sp states in an orthonormal basis of $\mathcal H_p$, where $d_p=\dim\mathcal H_p$. In terms of these, an arbitrary single-occupancy pure state takes the form
\begin{equation}
\ket{\Psi_N^{so}} =
\sum_{i_1,\ldots,i_N}
\Gamma_{i_1,\ldots,i_N}\,
c^\dagger_{1i_1}\cdots c^\dagger_{Ni_N}\ket{0},
\label{eq: Nfstate}
\end{equation}
with $\sum_{i_1,\ldots,i_N}
|\Gamma_{i_1,\ldots,i_N}|^2=1$.

The single-occupancy constraint allows each subspace $\mathcal H_p$ to be identified with a distinguishable subsystem. Consequently, single-occupancy states are in one-to-one correspondence with states of $N$ distinguishable systems~\cite{chen2015universal}, through the
isomorphism $\mathcal I: \mathcal H=\bigotimes_{p=1}^N\mathcal H_p \rightarrow\mathcal F_N^{so}$, such that $|i_1\rangle\otimes\cdots\otimes|i_N\rangle \rightarrow
c^\dagger_{1i_1}\cdots c^\dagger_{Ni_N}|0\rangle$. The map $\mathcal I$ defines a unitary isomorphism, as it preserves inner products and maps an orthonormal basis of $\mathcal H$
onto one of $\mathcal F_N^{so}$.

This identifies the states of $N$ distinguishable systems with a particular sector of the fermionic Hilbert space. However, recovering ET requires more than identifying its states, since its free operations are built from local transformations and measurements. We must therefore establish how these operations are represented under the same  correspondence. For this purpose we note that the previous correspondence naturally extends to arbitrary operators $O:\mathcal H\to\mathcal H$, which act on the single-occupancy sector through $\mathcal I O\mathcal I^\dagger$. In particular, the matrix units are represented by $\bigotimes_{p=1}^N|i_p\rangle\langle j_p| \to
\prod_{p=1}^N c^\dagger_{pi_p}c_{pj_p}$. For a factorized operator
$O=\bigotimes_{p=1}^N O_p$, this representation takes the simple form $O \to \hat O=\mathcal I O\mathcal I^\dagger$, where
\begin{equation}
\hat{O}  = \left.\bigwedge^N\tilde O\right|_{\mathcal F_N^{so}},
\qquad \tilde O=\bigoplus_{p=1}^N O_p. \label{seprep}
\end{equation}

Thus, the tensor-product structure of local operators is recovered from the exterior power of a block-diagonal single-particle operator. Since LOCC protocols are built from such local transformations, we are led to the following result, which applies more generally to separable maps. A sketch of the proof is given in the End Matter.

\begin{prop}\label{prop: separable_operators}
Every separable map acting on $\mathcal H=\bigotimes_{p=1}^N\mathcal H_p$ admits, on the single-occupancy sector $\mathcal F_N^{so}$, a Kraus representation with operators $\hat M^r = \left.\wedge^N \tilde{M}^r\right|_{\mathcal F_N^{so}}$, where
\begin{equation}
\tilde M^r=\bigoplus_{p=1}^N M_p^r,
\qquad
M_p^r:\mathcal H_p\to\mathcal H_p.
\end{equation}
\end{prop}

Proposition~\ref{prop: separable_operators} establishes that the product structure of separable operations is preserved by the single-occupancy encoding. Together with the identification of pure product states with single-occupancy Slater determinants (SDs), this allows us to recover the free sets of ET within the fermionic description. Specifically, free states form the convex hull of these SDs, while LOCC corresponds to the subset of separable maps obtained by sequentially composing local instruments     conditioned on previous outcomes.

So far, we have therefore translated both the states and the operators of ET into second quantization, with single occupancy and block-diagonal transformations encoding distinguishability and locality, respectively. The next step is to remove these restrictions and determine whether the resulting states and operations belong to a fermionic QRT. 

\prlhead{Extension to the indistinguishable regime} By construction, the factorized operators in Eq.~\eqref{seprep} preserve the single-occupancy sector, since their block-diagonal structure prevents mixing between different subspaces $\mathcal H_p$. To extend ET to indistinguishable fermions, we lift this locality constraint by allowing arbitrary single-particle matrices $\tilde M^r\in\mathbb C^{n\times n}$, not necessarily of the form $\bigoplus_{p=1}^N M_p^r$, which can mix these subspaces. Their induced action $\bigwedge^N \tilde M^r$ is then defined on the full $N$-fermion space $\mathcal F_N$. At the level of states, this extension is immediate. Allowing transformations between all single-particle modes enlarges the pure free states from single-occupancy SDs to arbitrary SDs. For operations, however, we must still establish that the exterior-power transformations can be implemented using PFLO.

Indeed, to implement these lifted operators as branches of free instruments, consider an arbitrary single-particle matrix $\tilde M\in\mathbb C^{n\times n}$. By polar decomposition, we can write $\tilde M= \tilde U \tilde P$, where $\tilde P=\sqrt{\tilde M^\dagger\tilde M}$ is positive semidefinite and $\tilde U$ is unitary. Consequently, the corresponding $N$-fermion operator factorizes as
$\bigwedge^N\tilde M=(\bigwedge^N\tilde U)(\bigwedge^N\tilde P)$. Within the fixed-$N$ particle sector, both factors admit simple expressions in second quantization,
\footnotesize
\begin{equation}
\bigwedge^N\tilde U =
\left.e^{i\sum_{ij}H_{ij}a_i^\dagger a_j}
\right|_{\mathcal F_N}\!\!,
\quad\!\!\!
\bigwedge^N \tilde P =
\left.\prod_{i=1}^n
[1+(p_i-1)a_i^\dagger a_i]
\right|_{\mathcal F_N}\!\!,
\label{PFLO}
\end{equation}
\normalsize
with $H=H^\dagger$, where $p_i\geq0$ are the eigenvalues of $\tilde P$ and $a_i$ are the annihilation operators of the corresponding eigenmodes. The unitary factor in \eqref{PFLO} is a passive fermionic linear unitary, while the positive factor \eqref{PFLO}can be implemented probabilistically, up to normalization, using PFLO.

We thus obtain a physical realization of the exterior-power operators introduced above.  From here, we can then state the following proposition, whose complete proof is provided in the SM~\cite{SM}.

\begin{prop}\label{prop: lift_complement}
For any single-particle matrix $\tilde M\in\mathbb C^{n\times n}$ with $\operatorname{rank}(\tilde M)\geq N$,the operator $\bigwedge^N\tilde M$ can be realized, up to normalization (unnecessary if $\tilde M^\dagger\tilde M\leq\mathbb 1$), as a Kraus operator of a PFLO instrument, constructed by adaptively combining the following steps:
\begin{enumerate}
\item Attach an $m$-particle SD ancilla.
\item Implement the positive factor $\bigwedge^N\tilde P$ through passive linear unitary transformations and occupancy measurements on the ancillary modes.
\item Apply the passive linear unitary
$\bigwedge^N\tilde U$.
\end{enumerate}
\end{prop}

So far, we have two results that build towards the desired inclusion of ET within FPNG.
Proposition~\ref{prop: separable_operators} shows that every separable Kraus operator admits a fermionic representation, while Proposition~\ref{prop: lift_complement} shows that each nonzero exterior-power representation can be implemented as a branch of a PFLO instrument. It is therefore tempting to conclude that every LOCC protocol can be implemented using PFLO. 

There is, however, one remaining obstacle. The fact that individual Kraus operators can be realized as branches of free instruments does not guarantee that they can be implemented jointly as a complete free instrument. The difficulty can already be seen from the canonical second-quantized representation of local operators. Under the identification $|i_p\rangle\langle j_p| \mapsto c^\dagger_{pi_p}c_{pj_p}$, the local
completeness relation $\sum_i|i_p\rangle\langle i_p|=\mathbb 1_p$ is mapped to
$\sum_i c^\dagger_{pi}c_{pi}=\hat N_p$. Although $\hat N_p$ acts as the identity on the
single-occupancy sector, it is not the identity on $\mathcal F_N$, where site $p$ may be empty or contain multiple fermions. Thus, completeness within the single-occupancy sector does not automatically imply completeness on the full fermionic space. An explicit example of this failure is given in the End Matter. 

This small distinction is essential and far from trivial. Indeed, a collection of individually implementable fermionic Kraus operators need not constitute a physically implementable instrument with the same outcomes. To establish the inclusion of ET in FPNG, we must therefore reproduce entire LOCC instruments, including their outcome-conditioned transformations, rather than implementing each Kraus operator independently.

More precisely, for a Kraus-refined LOCC protocol
$\{M^r\}$ on $\mathcal H$, we seek a PFLO instrument
$\{\hat M^r\}$ on $\mathcal F_N$ such that 
\begin{equation}
\mathcal I^\dag \hat M^r\mathcal I=M^r,
\qquad
\sum_r (\hat M^r)^\dagger\hat M^r
=\mathbb 1_{\mathcal F_N}.
\label{eq: instrument_completion}
\end{equation}
The first condition ensures that each outcome has the correct action on the encoded distinguishable systems, while the second guarantees that the instrument is complete on the full fermionic space. Importantly, the failure of the canonical extension does not rule out the existence of another PFLO implementation. The question is whether such an implementation can always be found. The answer turns out to depend on the local dimension. Although every local qubit instrument admits a PFLO realization, this is no longer true for general local instruments in higher dimensions. This is captured by the following theorem, whose proof is sketched in the End Matter and fully derived in the SM~\cite{SM}.
\begin{theorem}\label{theo: single_instrument}
Every finite-round LOCC instrument admits a realization by PFLO on the single-occupancy sector if and only if all local subsystems are qubits.
\end{theorem}

Theorem~\ref{theo: single_instrument} establishes more than a correspondence between free states or a fermionic representation of individual Kraus operators. It shows that complete LOCC instruments can be implemented using PFLO. For a fixed single-occupancy partition into two-dimensional sites, imposing locality and distinguishability therefore recovers the full set of LOCC operations. Under the same restrictions, the free states of FPNG reduce to the convex hull of single-occupancy Slater determinants, which coincides with the set of separable states. Thus, for qubit systems, ET is recovered as a sub-theory of FPNG, both at the level of free states and of complete instruments.

Then, having established this inclusion, we can complete the hierarchy by lifting the
fixed-particle-number restriction. The free operations of FPNG are particular cases of the more general fermionic Gaussian operations, which allow particle-number-changing transformations while preserving fermion parity. In particular, passive FLO unitaries are extended to general Gaussian unitaries generated by quadratic fermionic Hamiltonians, including pairing terms. Similarly, the pure free states are extended from SDs to general fermionic Gaussian states, whose convex hull defines the free states of NG. This establishes the inclusion of FPNG within NG.

\prlhead{Resource classes} Given our hierarchy of free operations, we can now ask how the classification of resourceful states changes as locality, distinguishability, and particle-number restrictions are lifted. 

It is well known in entanglement theory that deterministic LOCC interconversion does not admit a simple classification, with the number of incomparable multipartite states growing
rapidly with system size~\cite{petrovich2026symmetry}. This motivates the study of SLOCC
entanglement classes, where two multipartite states belong to the same class if they are related by an invertible local operator~\cite{Dur.00,petrovich2026symmetry}. Analogous classifications have been studied for fermion systems, both with fixed particle number \cite{levay2008three}, where the role of SLOCC operations is played by the lifted action of $GL(\mathcal{H}_{\rm sp})$, and in Fock space \cite{SL.14}, where it is played by the
complexified Gaussian group. These classifications, however, were introduced through the corresponding transformation groups, without establishing whether their elements could be realized as branches of free fermionic instruments. In particular, once locality is abandoned, there is no longer an immediate reason to interpret the resulting classes as entanglement classes. 

Our operational framework provides the missing connection between these algebraic classifications and fermionic resource theories. As observed in~\cite{diaz2025unified},
equivalence relations analogous to SLOCC interconversion can be defined in general QRTs.
If the algebraic structure underlying the theory is a Lie algebra $\mathfrak g$, the set of unitary free operations (UFO) is $\mathcal G_{\rm UFO}=e^{\mathfrak g}$, and its complexification gives the group of complexified free operations (CFO),
$\mathcal G_{\rm CFO}=e^{\mathbb C\mathfrak g}$. For entanglement theory, complexification maps the local unitary group to the invertible local operators defining SLOCC. For FPNG and fermionic non-Gaussianity, complexification leads to
$GL(\mathcal H_{\rm sp})$ and the complexified Gaussian group, respectively, just as proposed in~\cite{levay2008three,SL.14}. Crucially, Proposition~\ref{prop: lift_complement} and its Gaussian extension (see SM~\cite{SM}) establish that every CFO transformation can be realized, up to normalization, as a branch of a free instrument. Therefore, states belonging to the same CFO class can be interconverted with nonzero probability using free operations. The classifications of~\cite{levay2008three,SL.14} thus acquire a direct resource-theoretic interpretation.

Moreover, the operational hierarchy derived above imposes a corresponding hierarchy on these classes. Since every invertible local operation is implementable within FPNG, and every FPNG CFO transformation is also available within NG, we obtain the following result, whose proof is given in the End Matter.

\begin{prop}\label{prop:SLOCC-class}
Under the identification ${\cal I}$, every SLOCC class is contained in a single CFO class of ${\rm FPNG}$, which is in turn contained in a single ${\rm NG}$ CFO class.
\end{prop}

Proposition~\ref{prop:SLOCC-class} implies that the classification cannot become finer as
the operational restrictions are lifted. Distinct SLOCC classes may merge into a single fermionic class, but a single SLOCC class cannot split into several classes. The extent to which this merging occurs depends on the system, as illustrated by the following examples.

\begin{obs}\label{obs: two-fermion_schmidt}
Two-fermion FPNG CFO classes coincide with the SLOCC classes of bipartite states, and are
labeled by the Slater rank. 
\end{obs}

Thus, for two fermions, allowing arbitrary particle-number-preserving CFO transformations
does not merge distinct bipartite SLOCC classes. Allowing general Gaussian transformations
can lead to a coarser classification, as illustrated by the four-mode case.

\begin{obs}\label{obs: four_modes}
In $\dim(\mathcal H_{\rm sp})=4$ each parity sector contains a single non-Gaussianity CFO
class of resourceful states.
\end{obs}

For three qubits, the hierarchy reveals a more selective merging of entanglement classes.
The three biseparable SLOCC classes distinguish which qubit is separated from the other two. This distinction disappears in FPNG, since passive fermionic transformations can permute the three single-particle subspaces.

\begin{obs}\label{obs: bisep_classes}
The three biseparable SLOCC entanglement classes of three-qubit states fuse into a
single FPNG CFO class. \end{obs}

However, the enlarged set of fermionic operations does not erase all distinctions between genuinely multipartite entangled states. In particular, the W and GHZ classes remain inequivalent even under general Gaussian CFO transformations.

\begin{theorem}\label{theo: classes}
Under the identification ${\cal I}$, for $\dim(\mathcal H_{\rm sp})=6$, every $N=3$
FPNG CFO class and every odd-parity non-Gaussianity CFO class contains a three-qubit state. Moreover, states in the W and GHZ SLOCC classes belong to distinct CFO classes in both QRTs.
\end{theorem}

At fixed particle number the result is contained in the classification of~\cite{levay2008three}, and in Fock space it is consistent with that of~\cite{SL.14}. 
In the SM~\cite{SM}, we provide a direct proof extending the argument of~\cite{Dur.00}. In particular, the distinction persists because GHZ can be expressed as a superposition of two Gaussian states, whereas W cannot.

\prlhead{Discussion} An unexpected picture emerges from the hierarchy developed here. For qubits, entanglement theory is, in a precise operational sense, fermionic non-Gaussianity with extra rules. Fixing particle number, imposing single occupancy, and enforcing locality and classical communication recover not only the separable states, but the entire operational structure of LOCC. What makes this result nontrivial is not the possibility of encoding distinguishable systems into fermions (which is trivial, via e.g., Jordan--Wigner) but the fact that complete LOCC instruments can be implemented using free fermionic operations. Remarkably, even when this full inclusion fails in higher local dimensions, the correspondence between invertible operations survives, preserving the inclusion of their stochastic interconvertibility classes.

This hierarchy also reveals which distinctions between entangled states depend on the chosen partition into distinguishable subsystems. The merging of the three biseparable classes illustrates how distinctions can disappear once locality is abandoned. Yet not everything is washed away. The W and GHZ classes remain distinct even under the enlarged group of Gaussian transformations in Fock space. Thus, some features of multipartite entanglement survive not only the loss of distinguishability, but also the removal of particle-number conservation. The hierarchy therefore allows us to separate those features that depend on the restrictions imposed by ET from those that remain intrinsic to fermionic correlations, relative to the allowed Gaussian operations.

Beyond classification, the nested structure also has an impact on resource quantification.
For qubits, the inclusion relation between free operation sets implies that a monotone for either enclosing theory immediately provides a monotone for entanglement theory. Investigating which entanglement properties can be quantified in this way, and whether the full operational inclusion can be extended to higher local dimensions by enlarging the set of free operations, are natural directions for future work.

\section*{Acknowledgements}
    N.G. and R.R. acknowledge support from CONICET and CIC (R.R.) of Argentina. Work supported by CONICET PIP Grant No \nc{11220200101877CO}.  N.L.D., F.P. and M.C. were supported by the Laboratory Directed Research and Development (LDRD) program of Los Alamos National Laboratory (LANL) under project number 20260043DR. N.L.D. also acknowledges support by the Center for Nonlinear Studies at LANL. This work was also supported by the Quantum Science Center (QSC), a National Quantum Information Science Research Center of the U.S. Department of Energy (DOE).

\section*{Artificial Intelligence Disclosure}
The idea for this project was created by humans. The authors acknowledge the use of AI for the proof of Theorem~2, which the authors reviewed and rewrote to meet our clarity standards.

\bibliography{bibtex.bib,quantum.bib}

\clearpage
\newpage

\section{End Matter}

\subsection{Sketch of the proof of Proposition~\ref{prop: separable_operators}}

Note first that the second quantized form of an operator $M_p^{r} = \sum_{i, j} (M^{r}_p)_{ij} \ketbra{i_p}{j_p}$ on site $p$ is of the form $\hat{M}^{r}_p = \sum_{i, j} (M^{r}_p)_{ij}\; c_{pi}^\dagger c_{pj}$. Since number-preserving fermionic bilinears acting on distinct subspaces commute, products of local operators reproduce separable operators on the single-occupancy sector. The resulting representation is equivalent to the exterior-power construction in the proposition. A full proof is given in the Supplemental Material (SM)~\cite{SM}.

\subsection{Completeness of fermionic instruments}

Consider two distinguishable qubits encoded into the single-occupancy sector of two fermions in four modes, with $\mathcal H_{\rm sp}=\mathcal H_A\oplus\mathcal H_B$
and $\dim\mathcal H_A=\dim\mathcal H_B=2$. A projective measurement of the first qubit is
described by
\begin{equation}
M^0=|0_A\rangle\langle 0_A| \otimes\mathbb 1_B,
\qquad
M^1=|1_A\rangle\langle 1_A| \otimes\mathbb 1_B,
\end{equation}
which satisfies $(M^0)^\dagger M^0+(M^1)^\dagger M^1=\mathbb 1_A\otimes\mathbb 1_B$. The corresponding exterior-power operators are
\begin{equation}
\hat M^r =
\bigwedge\nolimits^2
\left(
|r_A\rangle\langle r_A| \oplus\mathbb 1_B
\right)
=
\left.c_{A,1-r}c^\dagger_{A,1-r}\right|_{\mathcal F_2},
\end{equation}
with $r=0,1$. 
Their restrictions to the single-occupancy sector reproduce the original qubit measurement. However, they do not form a complete instrument on
$\mathcal F_2$. In fact, we trivially find
\begin{equation}
(\hat M^0)^\dagger \hat M^0+
(\hat M^1)^\dagger \hat M^1
=2\mathbb 1_{\mathcal F_2}-\hat{N}_A,
\end{equation}
with $\hat{N}_A$ the number operator in the modes $A$. In particular, on the sector with both fermions in $\mathcal H_A$, the same sum is zero.

On the other hand, a simple alternative definition
$\hat M^{0'}=c_{A1}c^\dagger_{A1}$,
$\hat M^{1'}=\mathbb 1-c_{A1}c^\dagger_{A1}=c^\dagger_{A1}c_{A1}$
closes to the identity in the whole Fock space, while preserving the single-occupancy sector and reproducing the original qubit measurement there. This follows from the simple observation that
$|1_A\rangle \langle 1_A|=\mathbb 1_A-|0_A\rangle \langle 0_A|$, holding for local dimension $2$.

Let us also remark that the failure of completeness under a naive lifting need not reduce to a scalar factor at fixed local particle numbers. To show this concretely, let us consider three qubits encoded into three fermions in six modes. The complete LOCC instrument
\begin{equation}
\begin{aligned}
M^0&=|0_A\rangle \langle 0_A| \otimes\mathbb 1_B\otimes\mathbb 1_C,\\
M^1&=|1_A\rangle \langle 1_A|\otimes|0_B\rangle \langle 0_B|\otimes\mathbb 1_C,\\
M^2&=|1_A\rangle \langle 1_A|\otimes |1_B\rangle \langle 1_B| \otimes\mathbb 1_C
\end{aligned}
\end{equation}
leads to 
\begin{equation}
\sum_{r=0}^2(\hat M^r)^\dagger \hat M^r
=\mathbb 1-\hat{n}_{A1}
+(\mathbb 1-\hat{n}_{A0})(2-\hat{N}_B)\,,
\end{equation}
where
$\hat{n}_{p i}=c^\dagger_{p i}c_{p i}$. 
Simple examples show that this sum cannot be of the form $f(\hat{N}_A,\hat{N}_B,\hat{N}_C)\mathbb 1$.

\subsection{Sketch of the proof of Theorem~\ref{theo: single_instrument}}

LOCC instruments are constructed by sequentially composing instruments acting on a single site. Since classical post-processing and conditioning are already included in the PFLO set, we can focus on the instruments that can be implemented on a single site.

The key observation is that every local PFLO instrument can be resolved into an adaptive tree of binary measurements, whose POVM effects at each node take the form
\begin{equation}
E_0=\alpha\mathbb 1+\beta|u\rangle\langle u|,
\qquad
E_1=(1-\alpha)\mathbb 1-\beta|u\rangle\langle u|.
\end{equation}
While every binary qubit effect admits this form,
the restriction is nontrivial for higher local
dimensions. As shown in the SM, it prevents the
implementation of certain coherent single-Kraus
instruments, even using adaptive PFLO protocols.

\subsection{Proof of Proposition~\ref{prop:SLOCC-class}}

Under ${\mathcal I}$, local unitaries are of the form $\wedge^N \tilde{U}$ for block diagonal passive linear unitaries (Eq. \eqref{seprep}), and hence a particular case of passive linear unitaries. These are in turn included in the set of gaussian unitaries. The same inclusions hold for the corresponding Lie algebras, and complexification preserves them, so the ensuing CFO groups are nested as well. Since every orbit of a subgroup is contained in a single orbit of the group, the result follows.

\clearpage

\appendix
\setcounter{lemma}{0}
\setcounter{theorem}{0}
\setcounter{proposition}{1}
\renewcommand{\tablename}{Appendix Table}

\clearpage
\onecolumngrid
\appendix

\begin{center}
	{\large \bf Supplemental Material for ``Nested resource theories of entanglement and fermionic non-gaussianity''} 
\end{center}

\section{Proof of Proposition \ref{prop: separable_operators}}
\begin{proof}
Start by noting that, for $M^r_p :\mathcal H_p \to \mathcal H_p$ and $\ket{\Psi_N} \in \bigotimes_{p}^N \mathcal H_p$, we have
\begin{equation}
{\cal I} \left(\mathbf{1}_1 \otimes... \otimes M^r_p \otimes... \otimes \mathbf{1}_N \ket{\Psi_N}\right) = {\hat M}^r_p {\cal I} \left(\ket{\Psi_N} \right) 
\end{equation}    
where
\begin{equation}
    \begin{split}
        {\hat M}_p^{r} &= \sum_{i, j} (M_p^{r})_{i j}\; {c_p^\dagger}_{i} {c_p}_{j}, \label{eq: localfop} \\ 
        M_p^{r} &= \sum_{i, j} (M_p^{r})_{ij}\; \ketbra{i_p}{j_p}
    \end{split}
\end{equation}
with $c^\dag_{p i}\ket{0} = \ket{i_p}$. It is easy to check that the action of the one-body operator in \eqref{eq: localfop} on $\ket{\Psi_N^{so}}$ is that of the local operator on $\ket{\Psi_N}$.
    
It follows then that any separable map —and therefore any LOCC map— will admit a description in terms of Kraus operators of the form
\begin{equation}
    {\hat M}^r = \sum_{\substack{i_1, ...i_N\\ j_1 ...j_N} } M^{r}_{j_1 i_1} \cdots M^{r}_{j_Ni_N} {c^\dagger_1}_{j_1}{c_1}_{i_1} \cdots {c^\dagger_N}_{j_N}{c_N}_{i_N}, \label{eq: localkraus}
\end{equation}
which is just the second quantized representation of the operator
    \begin{equation}
        {M}^r = \sum_{\substack{i_1, \ldots i_N\\ j_1 \dots j_N} } M^{r}_{j_1 i_1} \cdots M^{r}_{j_Ni_N} |j_1\rangle \langle i_1|\otimes \cdots \otimes |j_N\rangle\langle i_N|,\label{eq: localkraus_tensor}
    \end{equation} 
but since the matrices $M_p^{r}$ have orthogonal supports for different $p$ we can write
\begin{equation}
        {\hat M}^r = \sum_{\substack{i_1, \ldots i_N\\ j_1 \ldots j_N} } M^{r}_{j_1 i_1} \cdots M^{r}_{j_Ni_N} {c^\dagger_1}_{j_1} \cdots {c^\dagger_N}_{j_N}{c_N}_{i_N} \cdots {c_1}_{i_1} , \label{eq: localkraus_reordered}\,.
\end{equation}
On the single-occupancy sector, defining $\tilde M^r = \bigoplus_p^N M_p^{r}$ rewrite it once again as
\begin{equation}
{\hat M}^r = \frac{1}{N!}\sum_{\substack{i_1,\ldots, i_N \\ j_1, \ldots, j_N}} \tilde M^r_{j_1i_1} \cdots \tilde M^r_{j_N i_N}\; c^\dag_{j_1} \cdots c^\dag_{j_N} c_{i_N} \cdots c_{i_1}. \label{eq: separable_kraus}
\end{equation}
Note that the blocks of $\tilde M^r$ contain the matrix elements of the $N$ different Kraus operators acting across the $N$ sites, and thus we dropped the site index in the creation/annihilation operators, for they are no longer needed. Lastly, note that as written in \eqref{eq: separable_kraus}, we can recognize that ${\hat M}^r$ is of the form $\left.\wedge^N \tilde{M}^r\right|_{\mathcal F_N^{\mathrm{so}}}$, since by definition for any single particle operator $\tilde O$ and single particle vectors $v_1, ..., v_N$ the operator $\wedge^N \tilde O$ satisfies
\begin{equation}
    \wedge^N \tilde O (v_1\wedge \cdots \wedge v_N) = (\tilde Ov_1)\wedge \cdots (\tilde Ov_N).
\end{equation}
\end{proof}

\section{Completeness beyond exterior-power operators} \label{app: single_mode_wedge} 

If an exterior-power Kraus operator
$\wedge^N\widetilde M^r$ were to be completed by
a single additional exterior-power Kraus operator, then the complement of its effect, $\mathbb{1}_{\mathcal F_N} -\wedge^N ((\tilde{M}^r)^\dag\tilde{M}^r)$ should also be of the form $\wedge^N ((\tilde{C}^r)^\dag\tilde{C}^r)$ for some operator $\tilde{C} : \mathcal H_{\rm sp}\mapsto{\mathcal H_{\rm sp}}$, but this is not the case in general. The simplest example illustrating this difficulty is that of a single mode projective measurement $\{\tilde{M}^0 = \ketbra{\phi}{\phi}, \tilde{M}^1 = \mathbb{1}-\ketbra{\phi}{\phi}\}$, with $\ket{\phi}\in\mathcal H_{\rm sp}$. Here a direct calculation shows that $\wedge^N\tilde{M}^1 = a_\phi a^\dag_\phi$, i.e., it is the projector onto the subspace of states having an empty mode $\ket{\phi}$, but it is easy to see that $\wedge^N \tilde{M}^0 = 0$ for $N>1$, so $\wedge^N ((\tilde{M}^0)^\dag \tilde{M}^0) + \wedge^N ((\tilde{M}^1)^\dag\tilde{M}^1)\neq \mathbb{1}_{\mathcal F_N}$. In fact, there is no operator $\tilde{C}$ such that $\wedge^N (\tilde{C}^\dag\tilde{C}) + \wedge^N ((\tilde{M}^1)^\dag\tilde{M}^1) = \mathbb{1}_{\mathcal F_N}$, as we show below.

Suppose there is $\tilde{C}:{\mathcal H_{\rm sp}}\to {\mathcal H_{\rm sp}}$ such that $\wedge^N (\tilde{C}^\dag\tilde{C}) = \mathbb{1}_{\mathcal F_N} - \wedge^N(\mathbb{1}-\ketbra{\phi}{\phi})$, with $\ket{\phi}\in{\mathcal H_{\rm sp}}$ and $1<N<{\rm dim}(\mathcal H_{\rm sp})$. By definition,
\begin{equation}
    {\rm Im}(\wedge^N (\tilde{C}^\dag\tilde{C})) = {\rm span}\{\ket{\phi}\}\wedge \left[\wedge^{N-1} \left({\rm span}\{\ket{\phi}\}\right)^\perp\right], \label{eq: image}
\end{equation}
and thus any $N$-particle SD state having an occupied mode $\ket{\phi}$ is an element of this image. 

Since $\phi\wedge v_2 \wedge... \wedge v_N\in {\rm Im}(\wedge^N (\tilde{C}^\dag\tilde{C}))$ implies ${\rm span}\{\phi, v_2,..., v_N\}\subset{\rm Im} (\tilde{C}^\dag\tilde{C})$ and \emph{all} SD with a particle in $\ket{\phi}$ belong to ${\rm Im}(\wedge^N (\tilde{C}^\dag\tilde{C}))$, it follows that ${\rm Im}(\tilde{C}^\dag\tilde{C}) = {\mathcal H_{\rm sp}}$. But then we have ${\rm Im}(\wedge^N (\tilde{C}^\dag\tilde{C}))=\wedge^N {\mathcal H_{\rm sp}} = {\cal F}_N$, contradicting \eqref{eq: image}.

\section{Proof of Proposition \ref{prop: lift_complement}}

\begin{proof}
    Recall that there is always a singular value decomposition $\widetilde M=\widetilde U\widetilde J\widetilde V^\dagger$, with $\widetilde U,\widetilde V$ unitary and $\widetilde J$ a diagonal positive semidefinite (PSD) matrix with entries $p_i\geq 0$. Rescaling $\widetilde M$ by a positive scalar, if necessary, we may assume $p_i\leq 1$; this only rescales its $N$-particle lift. Lifting the operator to the $N$-particle sector then yields
    \begin{equation}
    \begin{split}
        \wedge^N(\tilde M) &= \wedge^N(\tilde{U}) \wedge^N(\tilde{J}) \wedge^N(\tilde{V}^{\dag}) \\
        &=\hat U\hat J\hat V^{\dag}, \label{eq: wedge_SVD}
    \end{split}
    \end{equation}
where $\widehat U$ and $\widehat V$ are passive linear unitaries and
    \begin{equation}
        \wedge^N(\tilde{J}) = \sum_{|S|=N}P_S\, A^\dag_S A_S, \label{eq: psd_factor}
    \end{equation}
    with $A^\dag_S = \Pi_{i\in S} a^\dag_i$, $P_S = \Pi_{i\in S}p_i$ and $S\subset \{1, ..., n\}$. So the $N$-particle lift of the factor $\tilde J$ is PSD diagonal in a SD basis of ${\cal F}_N$, which is expected from the moment we generalized pure product states to pure SD states. 

    Remarkably, any operator of the form \eqref{eq: psd_factor} can be realized with a protocol involving only PFLO operations. Let $\tilde{J} \in{\cal B} (\mathcal H_{\rm sp})$ with spectral decomposition $\tilde{J} = \sum_i p_i \ket{i}\bra{i}$. The $N$-th exterior power of this operator is of the form \eqref{eq: psd_factor}, which we can think of as the restriction to the $N$-particle sector of the operator
    \begin{eqnarray}
        \hat J = \Pi_{i=1}^n [a_ia^\dag_i + p_i a^\dag_ia_i] \label{eq: fullJ}
    \end{eqnarray}
    We can realize each of the factors in this product as follows: attach an empty mode ancilla $\ket{b_i}$, and then perform the beamsplitter unitary
    \begin{eqnarray}
        \hat U_i(\theta_i) = {\rm exp}[\theta_i(a^\dag_ib_i - b^\dag_ia_i)] \label{eq: beamsplitter}
    \end{eqnarray}
    where $\theta_i$ is chosen so that $\cos(\theta_i) = p_i$. The action of this unitary reads
    \begin{equation}
        \begin{split}
            \hat U_i(\theta_i)\ket{0_{a_i}0_{b_i}} &= \ket{0_{a_i}0_{b_i}} \\
            \hat U_i(\theta_i)\ket{1_{a_i}0_{b_i}} &= \cos(\theta_i) \ket{1_{a_i}0_{b_i}} - \sin(\theta_i)\ket{0_{a_i}1_{b_i}}
        \end{split}
    \end{equation}
    Measuring and discarding the ancilla in the empty state in both cases —this requires an extra unitary in the unsuccessful branch— results in the Kraus operators
    \begin{equation}
        \hat M_i^0 = a_ia^\dag_i + \cos(\theta_i)a^\dag_ia_i,\; \hat M_i^1 = \sin(\theta_i) a^\dag_ia_i \label{eq: gen1mchannel}
    \end{equation}
    So we can get the action of $\hat M_i^0$ on the state, which is the $i$-th factor on \eqref{eq: fullJ}, and the full operator can be realized via composition of the given procedure over all modes as $\hat J = \Pi_{i=1}^n\hat M_i^0$, which constitutes the success branch of a mode-wise filtering operation.    
\end{proof}

For the extension to general fermionic Gaussian
operations, we introduce the Majorana operators
$\gamma_{2i-1}=a_i+a_i^\dagger$ and
$\gamma_{2i}=-i(a_i-a_i^\dagger)$, satisfying
$\{\gamma_i,\gamma_j\}=2\delta_{ij}$. The construction extends directly to gaussian CFO operators. Any element $\hat G$ which is an exponential of an element of the complexified gaussian algebra admits a Cartan decomposition $\hat G = \hat U_G\,e^{\hat H}$, with $\hat U_G$ a gaussian unitary and $\hat H = \tfrac{i}{4} \sum_{ij} h_{ij}\gamma_i\gamma_j$, $h$ real antisymmetric, a hermitian quadratic operator. The latter is diagonalized by a gaussian unitary $\hat W$, so that
\begin{equation}
    \begin{split}
    e^{\hat H}=&\, \hat W \Big[\prod_k e^{\varepsilon_k (a_k^\dagger a_k-1/2)}\Big] \hat W^\dagger\; \\
    \propto& \; \hat W \Big[\prod_k \big(a_ka_k^\dagger + e^{\varepsilon_k} a_k^\dagger a_k\big) \Big] \hat W^\dagger.
    \end{split}
\end{equation}
Up to normalization, each factor with $\varepsilon_k\leq0$ is the filter $\hat M_k^0$ in \eqref{eq: gen1mchannel}. Each factor with $\varepsilon_k>0$ is proportional to $a_k^\dagger a_k+e^{-\varepsilon_k}a_ka_k^\dagger$,
which is realized in the same way using an occupied ancillary mode $b_k$: the beamsplitter \eqref{eq: beamsplitter} leaves $|1_{a_k}1_{b_k}\rangle$ invariant and maps $|0_{a_k}1_{b_k}\rangle$ to $\cos\theta_k|0_{a_k} 1_{b_k}\rangle + \sin\theta_k|1_{a_k} 0_{b_k}\rangle$, so postselecting the ancilla occupied yields $a_k^\dagger a_k + \cos\theta_k \, a_k a_k^\dagger$. Hence every gaussian CFO operator is, up to normalization, the successful branch of a free gaussian filter.

\section{Proof of Theorem \ref{theo: single_instrument}}

For finite-round LOCC protocols, it suffices to consider instruments acting on a single site $p$ with one-particle space $\mathcal H_p$. So in what follows we will prove that a general local instrument on a site can be implemented via PFLO when local dimension is $2$, but such implementation fails for higher dimensions. We divide the theorem into three lemmas. The first of them is about the kind of local operations that can be implemented by free FPNG operations.

\begin{lemma}\label{prop: local PFLO maps}
Any local instrument on a single-occupancy site, implementable by means of PFLO operations, can be described as an adaptive binary tree in which the POVM effects at each node are of the form
    \begin{equation}
        E_0 =\alpha\mathbb{1} + \beta\ket{u}\bra{u}; E_1 = (1-\alpha) \mathbb{1} -\beta \ket{u}\bra{u} \label{eq: binary effects}
    \end{equation}
\end{lemma}

\begin{proof}
PFLO operations include passive linear unitaries, single-particle mode occupancy measurements, appending and discarding Slater determinant ancillary states, and classical post-processing. The most general PFLO instrument thus consists of a tree of adaptive binary maps, where each node comprises the following steps:
\begin{enumerate}
    \item Attach an $m$-particle Slater determinant ancilla
    $\ket{\phi_A}$.
    \item Perform a passive linear unitary $\hat U$ on the extended
    system.
    \item Perform an occupancy measurement of a mode $\ket{f}$
    in the extended single-particle space
    $\mathcal H_p\oplus\mathcal{H}_A$.
\end{enumerate}
Without loss of generality, we can assume $m\geq 1$, since an occupied spectator ancillary mode can always be appended without affecting the protocol.
The details of the applied operations may depend on the outcome history along the preceding path. Let us now calculate the effect of these operations on the state $\ket{\phi}\in\mathcal H_p$ of the system. After appending the ancillary state, the joint state is $\ket{\psi} = \ket{\phi} \wedge \ket{\phi_A}$, with $\ket{\phi_A} = a_1^\dagger\cdots a_m^\dagger\ket{0}$. Under the passive linear unitary, this state transforms as
\begin{equation}
    \hat U\bigl(\ket{\psi}\bigr) 
    = \tilde{\phi}^\dagger b_1^\dagger\cdots b_m^\dagger\ket{0},
\end{equation}
with $\ket{\tilde{\phi}}=\tilde U\ket{\phi}$. The one-particle orbitals associated with the operators $\{b_j^\dagger\}_{j=1}^{m}$ span a space $\mathcal{S}$ and can be chosen so that
\begin{equation}
    \ket{b_1} = \frac{P_{\mathcal{S}}\ket{f}}{\sqrt{\bra{f}P_{\mathcal{S}}\ket{f}}},
\end{equation}
where $P_{\mathcal{S}}$ denotes the projector onto $\mathcal{S}$.

Conditioned on finding the measured mode $\ket{f}$ occupied, the unnormalized post-measurement state is
\begin{equation}
    f^\dagger f \hat U\ket{\psi} = f^\dagger \left[ \braket{f|\tilde U}{\phi}\,b_1^\dagger - \braket{f}{b_1}\, \tilde{\phi}^\dagger \right] b_2^\dagger\cdots b_m^\dagger\ket{0}.
\end{equation}
Defining $\tilde A_0$ by the relation
\begin{equation}
    \tilde A_0\ket{\phi} = \left[ \braket{f|\tilde U}{\phi}\,b_1^\dagger - \braket{f}{b_1} \, \tilde{\phi}^\dagger \right]\ket{0},
\end{equation}
we can write the squared norm of the post-measurement state as
\begin{equation}
    \begin{aligned} \bigl\|f^\dagger f \hat U\ket{\psi}\bigr\|^2 &= \bra{\phi}\tilde A_0^\dagger \tilde A_0\ket{\phi}\\ 
    &= \bra{\phi} \left( \alpha \mathbb{1}+\beta\ket{u}\bra{u} \right) \ket{\phi},
\end{aligned}
\end{equation}
where $\alpha = \bigl|\braket{f}{b_1}\bigr|^2$, $\ket{u} = \beta^{-1/2} P_{\mathcal H_p} \tilde U^\dagger\ket{f}$, and $\beta = \bra{f} \tilde U P_{\mathcal H_p} \tilde U^\dagger\ket{f}$, with $P_{\mathcal H_p}$ the projector onto $\mathcal H_p$. Here we note that when $\beta=0$, $\ket{u}$ can be chosen as any normalized vector in $\mathcal H_p$. Since this identity holds for every $\ket{\phi} \in \mathcal H_p$, we conclude that
\begin{equation}
    \tilde A_0^\dagger \tilde A_0 = \alpha \mathbb{1}+\beta\ket{u}\bra{u} = E_0\,,
\end{equation}
is a POVM effect on $\mathcal H_p$. Via polar decomposition we can write $\widetilde A_0=\widetilde T_0\sqrt{E_0}$, where $\widetilde T_0$ is a partial isometry that can be extended to a unitary on the enlarged single-particle space.

At this point it is worth noting that $\tilde A_0\ket{\phi}$ will in general have support beyond $\mathcal H_p$. However, since $\bra{f}\tilde A_0 \ket{\phi}=0$, it is easy to see that there is always a passive linear unitary satisfying
\begin{equation}
    \tilde V_0\ket{f}=\ket{a_1}, \qquad \tilde V_0\ket{b_j}=\ket{a_j} \quad\text{for all }j\geq2,
\end{equation}
and making the product $\tilde V_0\tilde T_0=W_0$ a unitary transformation with support on $\mathcal H_p$. The complete transformation on the whole state thus reads
\begin{equation}
    \hat V_0 f^\dagger f \hat U\ket{\psi} = \left(W_0\sqrt{E_0}\ket{\phi}\right)\ket{\phi_A}.
\end{equation}
The Kraus operator $M^0=W_0\sqrt{E_0}$ is therefore implemented on the system as a branch of a PFLO instrument.

If, instead, mode $\ket{f}$ is found to be empty, the unnormalized conditional state is
\begin{equation}
    f f^\dagger \hat U\ket{\psi} = g^\dagger a^\dagger_{\tilde A_1\phi} b_2^\dagger\cdots b_m^\dagger\ket{0},
\end{equation}
where $a^\dagger_{\tilde A_1\phi}$ denotes the creation operator associated with the vector $\tilde A_1\ket{\phi}$, $g^\dagger$ creates a particle in the state
\begin{equation}
    \ket{g} = \frac{P_{f^\perp}\ket{b_1}} {\sqrt{\bra{b_1}P_{f^\perp}\ket{b_1}}},
\end{equation}
and $\tilde A_1$ is a one-body map such that
\begin{equation}
    \bigl\|f f^\dagger \hat U\ket{\psi}\bigr\|^2 = \bra{\phi}\tilde A_1^\dagger \tilde A_1\ket{\phi} = \bra{\phi}E_1\ket{\phi},
\end{equation}
where $E_1=\mathbb{1}-E_0$, as required by the anti-commutation relation $f^\dagger f+f f^\dagger=1$. That is,
\begin{equation}
    E_1=(1-\alpha)\mathbb{1}-\beta\ket{u}\bra{u}.
\end{equation}
Reasoning as before, we can find a passive linear unitary $\hat V_1$ such that
\begin{equation}
    \hat V_1 f f^\dagger \hat U\ket{\psi} = \left(W_1\sqrt{E_1}\ket{\phi}\right)\ket{\phi_A},
\end{equation}
and hence the described node on the PFLO tree corresponds to a node on an adaptive tree of binary maps on $\mathcal H_p$.

Applying the construction described above throughout a protocol requires only to insert the corresponding decoding unitary after each resolved measurement outcome, and absorb its inverse into the next passive unitary along that branch. In this way the subsequent operations are left unchanged while expressing every intermediate conditional state as a single-particle state on $\mathcal H_p$, together with a fixed, input-independent Slater determinant ancilla. The latter can be retained, or discarded and reattached without changing the system operation. All these choices may depend on the preceding outcome history. Moreover, any discarding in the original protocol can be represented by measuring the discarded modes in an occupation basis and forgetting those outcomes; this leaves the reduced state of the retained modes unchanged. Thus the node-by-node construction gives an equivalent adaptive tree of binary single-Kraus instruments on the same system space $\mathcal H_p$ throughout.

The proof is hence complete, except for two extremal cases: $P_{\mathcal{S}} \ket{f} = 0$ and $P_{\mathcal{S}} \ket{f} = \ket{f}$. In the first case, we choose $\ket{b_1}$ arbitrarily among normalized vectors in $\mathcal S$, and the occupied-branch calculation remains valid with
\begin{equation}
    \tilde A_0|\phi\rangle=\langle f|\tilde U|\phi\rangle\,|b_1\rangle,\qquad E_0=\beta|u\rangle\langle u|.
\end{equation}
For the empty-branch we get $\ket{g}=\ket{b_1}$, and a compatible map is
\begin{equation}
    \tilde A_1\ket{\phi} = -P_{f^\perp}\tilde U\ket{\phi}, \qquad \tilde A_1^\dagger \tilde A_1=\mathbb{1}-\beta\ket{u}\bra{u}.
\end{equation}
When $P_{\mathcal{S}}\ket{f}=\ket{f}$, the measured orbital lies in the transformed occupied ancillary space. Since this space is orthogonal to $\tilde U\mathcal H_p$, one has
\begin{equation}
    \beta=0, \qquad E_0=\mathbb{1}, \qquad E_1=0.
\end{equation}
\end{proof}

The second lemma shows that any qubit instrument can be implemented via PFLO operations.

\begin{lemma}[Arbitrary local qubit instruments]
\label{prop: arbitrary-qubit-instrument-pflo}
Every finite quantum instrument acting on a single-occupancy local
qubit can be implemented by PFLO.
\end{lemma}

\begin{proof}
Consider a qubit channel described by operators $\{M^r\}_{r=1}^{R}$. Such an instrument can be decomposed into a binary tree of quantum measurements \cite{AO.08}. For example, define
\begin{equation}
    C_1= \sqrt{\mathbb{1}-(M^1)^\dagger M^1},
\end{equation}
so that the first binary node of the tree is $\{M^1,C_1\}$. Every binary qubit effect has the form \eqref{eq: binary effects}, and conversely every such effect admits a PFLO implementation. Indeed, write $E=\lambda_-\mathbb 1+(\lambda_+-\lambda_-)\ket{u}\bra{u}$, with $0\leq\lambda_-\leq\lambda_+\leq1$. Prepare an occupied ancillary mode $\ket{b}$ and an empty mode $\ket{v}$, and measure the occupancy of $\ket{f}=\sqrt{\lambda_-}\ket{b}+\sqrt{\lambda_+-\lambda_-}\ket{u}+\sqrt{1-\lambda_+}\ket{v}$. The effects are $E$ and $\mathbb 1-E$, and conditional passive unitaries provide the required Kraus polar factors.

Importantly, this construction also admits a complete realization outside the single-occupancy sector.
Writing $\hat n_u=c_u^\dagger c_u$, the two
square-root Kraus operators can be extended to
\begin{align}
\widehat K_0 &=
\sqrt{\lambda_-}(1-\hat n_u)
+\sqrt{\lambda_+}\hat n_u,\\
\widehat K_1 &=
\sqrt{1-\lambda_-}(1-\hat n_u)
+\sqrt{1-\lambda_+}\hat n_u.
\end{align}
These operators satisfy
$\widehat K_0^\dagger\widehat K_0+
\widehat K_1^\dagger\widehat K_1=\mathbb 1$
on the full Fock space. To realize these extensions, note that the measurement acts only on the modes $u$, $b$, and $v$. For either measurement outcome, the occupied orbital subspaces of the conditional states originating from an empty or occupied mode $u$ are nested whenever both states are nonzero. Hence, a conditional passive unitary can restore the original ancillary occupations while preserving the occupation of $u$. Moreover, bode phase rotations can be used to make both conditional amplitudes nonnegative. This realizes $\widehat K_0$ and $\widehat K_1$ through PFLO, with all other modes left unchanged.

Conditioned on the second outcome define, on the support of $C_1$,
\begin{equation}
    M^{\prime r}=M^r C_1^{+}, \qquad r=2,\ldots,R,
\end{equation}
where $C_1^{+}$ denotes the Moore-Penrose inverse. These operators
satisfy
\begin{equation}
    \sum_{r=2}^{R} (M^{\prime r})^\dagger M^{\prime r} = P_{\operatorname{supp}(C_1)}.
\end{equation}
They can be extended on the kernel of $C_1$ to form a complete qubit instrument without changing their action on its support. Repeating the binary construction recursively produces the original Kraus operators as the leaves of a PFLO binary tree.
\end{proof}

The inclusion of LOCC operations in the PFLO set for qubit systems follows directly as a corollary of this result.

\begin{corollary}[LOCC is contained in PFLO for local qubits] \label{cor:locc-pflo-qubits}
Let
\begin{equation}
    \mathcal H_{\rm sp} = \bigoplus_{p=1}^{N} \mathcal H_p, \qquad \dim(\mathcal H_p)=2 \quad \forall p,
\end{equation}
and let $\mathcal F_N^{\mathrm{so}}$ be the associated single-occupancy sector. Then every finite-round LOCC protocol acting on $\bigotimes_{p=1}^{N} \mathcal H_p$ has a PFLO realization on $\mathcal F_N^{\mathrm{so}}$. In particular,
\begin{equation}
    \mathrm{LOCC}_{2,\ldots,2} \subseteq \mathrm{PFLO} \quad \text{on}\quad \mathcal F_N^{\mathrm{so}}. \label{eq:locc-pflo-qubit-inclusion}
\end{equation}
\end{corollary}

\begin{proof}
An LOCC protocol is a sequence of local instruments whose choice may depend on the classical outcomes obtained at earlier steps. By Lemma~\ref{prop: arbitrary-qubit-instrument-pflo}, each local qubit instrument has a PFLO realization supported on the corresponding two-dimensional single-particle block and ancillary free modes. PFLO is closed under conditional composition and classical post-processing. Therefore the local instruments can be implemented sequentially with the same classical feed-forward as in the original LOCC protocol.
\end{proof}

Finally, the third lemma shows that the inclusion relation cannot hold for local dimension $3$ or higher. In fact, not even a general local instrument on a given site is implementable via PFLO. This is what we show below.

\begin{lemma}[No-go for generic local qudit instruments]
\label{prop:qudit-no-go}
Let site $p$ satisfy ${\rm dim}(\mathcal H_p)\geq3$. Consider a binary single-Kraus instrument defined by Kraus operators $\{M^0, M^1\}$, with $(M^0)^\dagger M^0+(M^1)^\dagger M^1 =\mathbb{1}$. If $E=(M^0)^\dagger M^0$ has at least three distinct eigenvalues, then this instrument cannot be realized exactly by PFLO using passive linear unitaries, free Slater ancillas, single-mode occupancy measurements, adaptive feed-forward, and classical post-processing.
\end{lemma}

\begin{proof}
Assume that such a PFLO realization exists. If the protocol acts on several sites, we fix the input states of all other sites to local pure states. These constitute a Slater determinant ancilla for the site under consideration and can be included among the ancillary modes of the protocol. Refine all classical randomness, all occupancy records, and all discarded ancillary degrees of freedom, and let $L_\ell$ denote the Kraus operator on the logical one-particle system associated with a complete leaf $\ell$.

The leaves are eventually grouped into the two reported outcomes $r=0,1$. Exact realization requires
\begin{equation}
    \sum_{\ell:r(\ell)=r} L_\ell\rho L_\ell^\dagger = M^r\rho (M^r)^\dagger. \label{eq:leaf-decomposition}
\end{equation}
The CP map on the right-hand side has Choi rank one. Hence every Kraus operator appearing in any Kraus representation of that map must be proportional to $M^r$. Therefore
\begin{equation}
    L_\ell=c_\ell M^{r(\ell)} \label{eq:leaf-proportional}
\end{equation}
for some complex coefficient $c_\ell$.

Consider now the first single-mode occupancy measurement in the protocol, and let $b$ denote one of its two outcomes. Its POVM effect on the original input is obtained by summing over all complete leaves descending from $b$:
\begin{align}
    F_b &= \sum_{\ell\succeq b} L_\ell^\dagger L_\ell \nonumber\\
    &= \alpha_b (M^0)^\dagger M^0 + \gamma_b (M^1)^\dagger M^1 \nonumber\\
    &= \gamma_b\mathbb{1} + (\alpha_b-\gamma_b)E, \label{eq:first-branch-affine-E}
\end{align}
where $\alpha_b,\gamma_b\geq0$ are sums of $|c_\ell|^2$ over the appropriate descendant leaves. If $\alpha_b\neq\gamma_b$, then Eq.~\eqref{eq:first-branch-affine-E} has exactly as many distinct eigenvalues as $E$, and therefore at least three. This contradicts Lemma~\ref{prop: local PFLO maps}, according to which the effect of a single-mode PFLO occupancy measurement has at most two distinct eigenvalues. Hence we get $\alpha_b=\gamma_b$, and therefore
\begin{equation}
    F_b\propto\mathbb{1}.\label{eq:first-uninformative}
\end{equation}
Since ${\rm dim}(\mathcal H_p)>1$, the effects in Eq.~\eqref{eq: binary effects} can be proportional to the identity only when $\beta=0$. Thus the measured mode has no component on the system space $\mathcal H_p$.

Conditional on either nonzero-probability outcome, the unknown one-particle state is carried forward by an input-independent passive isometry together with another fixed Slater ancilla. The first measurement can therefore be removed, with its input-independent passive transformation absorbed into the remainder of the protocol. Applying the same argument recursively shows that
every occupancy measurement must be input independent. The complete classical record, and hence the final reported outcome, would then also be independent of the input state. This is impossible because the target instrument has
\begin{equation}
    p(0|\psi) = \langle\psi|E|\psi\rangle,
\end{equation}
which is non-constant whenever $E$ has more than one eigenvalue. We have reached a contradiction.
\end{proof}

\section{Results on interconvertibility classes}

\subsubsection{Observation \ref{obs: two-fermion_schmidt}} 

\begin{proof}Let $\ket{\Psi_2}$ be a two-fermion state. In terms of canonical creation operators this state takes the form
\begin{equation}
    \ket{\Psi_2} = \frac{1}{2}\sum_{ij} \Omega_{ij} c^\dagger_i c^\dagger_j\ket{0}, \label{eq: 2fstate}
\end{equation}
with $\Omega$ a complex antisymmetric matrix. This matrix admits a skew-Takagi decomposition $\tilde U\Omega \tilde U^T = \bigoplus_k \sqrt{\lambda_k}\,J_k $, with $\tilde U$ unitary and $J_k = \left(\begin{smallmatrix} 0 & 1 \\ -1  &  0 \end{smallmatrix}\right)$.  Hence, there is a passive linear unitary $\hat T$ taking \eqref{eq: 2fstate} to its Slater decomposition \cite{SC.01}
\begin{equation}
    \hat T\ket{\Psi_2} = \sum_k \sqrt{\lambda_k}\, c^\dagger_k c^\dagger_{\bar k}\ket{0} \label{eq: 2dfstate}
\end{equation}
which is a single-occupancy state
provided that the partition satisfies
$\min(d_A,d_B)\geq r$, where $r$ is the Slater rank
of the state. In particular, a balanced partition
allows us to represent every possible Slater rank. Under the encoding, the Slater decomposition becomes
the Schmidt decomposition of a bipartite state.  It follows then that CFO classes coincide with two-particle SLOCC classes, which are defined by the Schmidt rank of the state in \eqref{eq: 2dfstate}, which coincides with the Slater rank of the fermion state. Conversely, under $\wedge^2\tilde M$, with $\tilde M$ invertible, the coefficient matrix transforms as $\Omega\mapsto \tilde M\Omega \tilde M^T$, which preserves its rank. Hence the Slater rank is invariant under FPNG CFO operators, and distinct SLOCC classes of \eqref{eq: 2dfstate} do not merge.
\end{proof}

\subsubsection{Observation \ref{obs: four_modes}}

\begin{proof}
It follows from the fact that all pure, even fermion states in four single-particle modes are equivalent via a Bogoliubov transformation to a pure two-qubit state, with gaussian states corresponding to product states and invertible local operators to gaussian CFO operators \cite{GR.15}. Moreover, a single-mode particle-hole transformation maps gaussian states and CFO classes from the even parity sector to the odd parity sector.
\end{proof}

\subsubsection{Observation \ref{obs: bisep_classes}}

\begin{proof}
    Let $\mathcal H_{\rm sp} = \mathbb{C}^6$ and $\ket{\Psi_3^{\rm so}}$ be a single occupancy three-particle state in the partition $\mathcal H_{\rm sp} = {\cal H}_A\oplus{\cal H}_B\oplus{\cal H}_C$ with ${\cal H}_{A(B, C)} = \mathbb{C}^2$. The ensuing biseparable SLOCC classes are: $A|BC, B|AC, C|AB$. Up in the hierarchy, in FPNG theory a unitary transformation permuting the site labels $A, B, C$ is a free operation, which connects the three biseparable classes, combining them into a single one.
\end{proof}

\subsection{Proof of Theorem \ref{theo: classes}}

\begin{proof}
We start by showing that any odd-parity state of a fermion system in 6 modes can be transformed into a three-particle state by means of a gaussian unitary.

\begin{lemma}
Any pure, odd-parity state of fermions in 6 modes can be converted into a three-particle state via a gaussian unitary.
\end{lemma}

\begin{proof}
Let $|\Psi^-\rangle$ be an arbitrary odd-parity state. The action of a Majorana operator results in a parity flip,
\begin{equation}
|\Psi^+\rangle=\gamma_1|\Psi^-\rangle = \alpha_0|0\rangle + \alpha_2|\Psi_2\rangle + \alpha_4|\Psi_4\rangle + \alpha_6|\bar 0\rangle,
\end{equation}
where $|\Psi_m\rangle$ is an $m$-particle state, $|\bar 0\rangle$ is the fully occupied state and $\sum_i|\alpha_i|^2=1$. Take $\hat U_0$ to be a gaussian unitary such that
\begin{equation}
|\langle\bar 0|\hat U_0|\Psi^+ \rangle|^2 = \max_{\hat U\,\mathrm{Gaussian}}|\langle\bar 0|\hat U|\Psi^+ \rangle|^2,
\end{equation}
and call $|\phi\rangle = \hat U_0|\Psi^+\rangle$. This maximum is nonzero, since the states $\hat U^\dagger |\bar 0\rangle$ include all even Fock states, which span the even sector.

Consider now the gaussian unitary $\hat V_Z(t)=\exp[t\hat K(Z)]$, where
\begin{equation}
\hat K(Z) = \sum_{i,j} \big[z_{ij} c_i c_j - z_{ij}^* c_j^\dagger c_i^\dagger \big],
\end{equation}
with $Z$ an antisymmetric complex matrix, so that $\hat K(Z)$ is anti-hermitian and $\hat K(Z)|\bar 0\rangle = \sum_{ij}z_{ij}c_ic_j| \bar 0\rangle$. These vectors span the entire four-particle space as $Z$ varies. Since $\hat V_Z(t) \hat U_0$ is gaussian, the function $f_Z(t) = |\langle\bar 0|\hat V_Z(t)|\phi\rangle|^2$ attains a maximum at $t=0$, so that
\begin{equation}
f_Z'(0)=-2\,\mathrm{Re}\Big[\langle\bar 0|\phi \rangle^* \sum_{ij}z_{ij}^* \langle c_i c_j\bar 0|\phi\rangle\Big] = 0.
\end{equation}
Replacing $Z\to iZ$ shows that the imaginary part vanishes too, and since $\langle\bar 0|\phi\rangle\neq0$ we get $\sum_{ij}z_{ij}^*\langle c_ic_j\bar 0|\phi\rangle = 0$ for every $Z$. Hence $|\phi\rangle$ has no four-particle component,
\begin{equation}
|\phi\rangle = \alpha_0'|0 \rangle + \alpha_2'|\phi_2\rangle + \alpha_6'|\bar 0\rangle.
\end{equation}
As stated in Observation \ref{obs: two-fermion_schmidt}, there is a passive unitary $\hat T$ taking $|\phi_2\rangle$ to its Slater form
\begin{equation}
\hat T|\phi_2\rangle = \sum_{k=1}^3\sqrt{\lambda_k}\,c_k^\dagger c_{\bar k}^\dagger|0\rangle,
\end{equation}
which is a single-occupancy state in the partition $\mathbb{C}^6 = \mathbb{C}^3\oplus\mathbb{C}^3$, while $|0\rangle$ and $|\bar 0\rangle$ are left invariant up to phases. Finally, a full particle-hole transformation on the first copy of $\mathbb{C}^3$, implemented by $\hat P = \gamma_1 \gamma_3 \gamma_5$ in this basis, maps the three terms into three-particle states. The complete transformation $\hat P \hat T \hat U_0 \gamma_1$ is gaussian: writing it as $\hat P \gamma' \hat T \hat U_0$, with $\gamma'=(\hat T \hat U_0) \gamma_1 (\hat T \hat U_0)^\dagger$ a real linear combination of Majorana operators, $\hat P \gamma'$ is a product of an even number of such combinations, and hence a gaussian unitary up to a phase.
\end{proof}

The lemma shows that every odd-parity non-gaussianity CFO class contains a
three-particle state. By~\cite{LV.08}, every three-particle state is related by an element of $GL(\mathcal H_{\rm sp})$ to a single-occupancy state, namely a Slater determinant, a biseparable three-qubit state, or a state in the W or GHZ class. This proves the first part of the theorem for both QRTs. We are thus left to show that the classes containing W and GHZ do not merge, which we do by extending the proof given in Ref.~\cite{Dur.00}.

As is the case for invertible local operations acting on qubit states, the minimal number of terms in a decomposition into Slater determinants is invariant under particle-number preserving CFO operations, and the minimal number of terms in a decomposition into gaussian states is invariant under gaussian CFO operations, since these map Slater determinants (gaussian states) to Slater determinants (gaussian states). The state $|GHZ\rangle$ is a superposition of two Fock states, which are both Slater determinants and gaussian states. It therefore suffices to show that $|W\rangle$ is not a superposition of two gaussian states: since Slater determinants are gaussian, it is then not a superposition of two Slater determinants either, and the classes do not merge in either QRT.

Write
\begin{equation}
|W\rangle=\frac{1}{\sqrt3}\big[c_1^\dagger c_4^\dagger c_6^\dagger + c_2^\dagger c_3^\dagger c_6^\dagger + c_2^\dagger c_4^\dagger c_5^\dagger\big]|0\rangle.
\end{equation}
A particle-hole transformation $\hat P_{246}$ on modes 2, 4 and 6 yields, up to signs, the two-particle state
\begin{equation}
|W'\rangle = \hat P_{246}|W\rangle = \frac{1}{\sqrt3}\big[c_1^\dagger c_2^\dagger + c_3^\dagger c_4^\dagger + c_5^\dagger c_6^\dagger\big]|0\rangle,
\end{equation}
which is already in Slater form, with Slater rank 3. Since $\hat P_{246}$ is a product of Majorana operators, it maps gaussian states to gaussian states, and $|W\rangle$ is a superposition of two gaussian states if and only if $|W'\rangle$ is. So suppose there exist unnormalized gaussian states $|\Psi_1\rangle$, $|\Psi_2\rangle$ such that
\begin{equation}
|W'\rangle=|\Psi_1\rangle+|\Psi_2\rangle.
\end{equation}
Since gaussian states have definite parity and $|W'\rangle$ is even, both $|\Psi_i\rangle$ must be even: otherwise the odd part of the right-hand side would not vanish. Moreover, since $|W'\rangle$ has no vacuum component, either both $|\Psi_i \rangle$ have nonzero vacuum overlap, or neither does.

\emph{Case 1: $\langle 0|\Psi_{1,2}\rangle\neq0$.} Gaussianity of these terms implies
\begin{equation}
|\Psi_i\rangle=\alpha_i\exp[\hat T_i]|0\rangle,
\end{equation}
with $\hat T_i$ quadratic in creation operators, and the constraint above forces the vacuum, four- and six-particle components to cancel. From the vacuum contribution we get $\alpha_2=-\alpha_1\equiv-\alpha$, which implies for the two-particle components
\begin{equation}
\hat T_2=\hat T_1-\frac{1}{\alpha}\hat W',
\end{equation}
with $\hat W'|0\rangle=|W'\rangle$. From the four-particle components we get $\hat T_1\wedge \hat T_1 = \hat T_2\wedge \hat T_2$, which combined with the previous condition results in
\begin{equation}
2\,\hat T_1\wedge \hat W'=\frac{1}{\alpha}\,\hat W'\wedge \hat W'.
\end{equation}
It follows that $\hat T_{1,2} = \pm\frac{1}{2\alpha}\hat W'+\hat K$, with $\hat K\wedge \hat W'=0$. Cancellation of the six-particle terms requires $\hat T_1^{\wedge3} = \hat T_2^{\wedge3}$, but, since $\hat K\wedge \hat W'=0$ eliminates all cross terms,
\begin{equation}
\hat T_1^{\wedge3} = \frac{1}{8\alpha^3}\hat W'^{\wedge3}+\hat K^{\wedge3},\qquad
\hat T_2^{\wedge3} = -\frac{1}{8\alpha^3}\hat W'^{\wedge3}+\hat K^{\wedge3},
\end{equation}
so we arrive at $\hat W'\wedge \hat W'\wedge \hat W'=0$, which is absurd, since $\hat W'^{\wedge3} \propto c_1^\dagger c_2^\dagger c_3^\dagger c_4^\dagger c_5^\dagger c_6^\dagger$.

\emph{Case 2: $\langle 0|\Psi_{1,2}\rangle=0$.} By the Bloch--Messiah decomposition \cite{BM.62}, a gaussian state with vanishing vacuum overlap can be written as $|\Psi_i\rangle = \hat U_i\,c_1^\dagger\cdots c_{m_i}^\dagger \prod_k(u_k + v_kc_k^\dagger c_{\bar k}^\dagger)|0\rangle$,
with $\hat U_i$ passive, $u_k\neq0$ and $m_i\geq2$ even. Its lowest particle-number component is therefore an $m_i$-particle Slater determinant. If $m_1=m_2=2$, the two-particle component of $|W'\rangle$ is a sum of two two-particle Slater determinants, and has Slater rank at most 2, which is absurd. If $m_1=2<m_2$, it is a single Slater determinant, which is equally absurd, and if $m_1, m_2\geq4$ there is no two-particle component at all.

Thus $|W\rangle$ cannot be expressed as a superposition of only two gaussian states, and the enlarged classes W and GHZ do not merge, neither in the QRT of FPNG nor in that of non-gaussianity.
\end{proof}

\end{document}